\documentclass[fleqn,usenatbib]{mnras}
\IfFileExists{lmodern.sty}{\usepackage{lmodern}}{\usepackage{ae,aecompl}}
\usepackage[T1]{fontenc}
\usepackage[utf8]{inputenc}
\usepackage{textcomp}
\usepackage{cmap}
\input{glyphtounicode}
\usepackage{graphicx}
\usepackage{amsmath}
\usepackage{amssymb}
\usepackage{booktabs}
\usepackage{xcolor}

\newcommand{\markcol}{black}
\newcommand{\revcol}{red}

\newcommand{\new}[1]{\textcolor{\markcol}{#1}}
\newenvironment{newtext}{\par\color{\markcol}}{\par}

\newcommand{\BITSGOOD}{1.92}
\newcommand{\BITSMSP}{0.20}

\newcommand{\BITSYOUNG}{1.10}

\newcommand{\CEILRone}{3.59}
\newcommand{\CEILRoneCI}{3.59^{+0.21}_{-0.20}}

\newcommand{\COVCALB}{93.2}
\newcommand{\COVCALC}{97.1}
\newcommand{\COVCALJ}{95.1}

\newcommand{\COVNOMJ}{44.7}

\newcommand{\DEGNOBJ}{60}

\newcommand{\DEGREDHI}{5.70}
\newcommand{\DEGREDLO}{1.06}

\newcommand{\DEGSLOPECEIL}{2.20^{+0.21}_{-0.29}}

\newcommand{\DEGSLOPEOBS}{0.43^{+0.29}_{-0.26}}

\newcommand{\DIVB}{1\times10^{-9}}

\newcommand{\DUPDEV}{$2.2\times10^{-7}$}
\newcommand{\DUPNACC}{14~per~cent}

\newcommand{\FRACFULLA}{48}
\newcommand{\FRACFULLZ}{54}

\newcommand{\FRACWORSE}{77}
\newcommand{\FRACZERO}{35}

\newcommand{\GAINLAGR}{0.12}

\newcommand{\GAINVISR}{0.18}

\newcommand{\HEMIOK}{50}

\newcommand{\MAXBINS}{200}

\newcommand{\MEDNCOMP}{7.5}

\newcommand{\MIXHICOND}{2.40}

\newcommand{\MIXLOCOND}{1.99}

\newcommand{\MLABASE}{20.81}
\newcommand{\MLAMAE}{13.05 \pm 0.20}

\newcommand{\MLQWREAL}{17.6}

\newcommand{\MLZBASE}{40.22}
\newcommand{\MLZFMAE}{12.59 \pm 0.19}
\newcommand{\MLZMAE}{40.20 \pm 0.54}
\newcommand{\MSPSPANA}{87.5}

\newcommand{\NALL}{294}
\newcommand{\NALPHA}{36}

\newcommand{\NCEILDRAW}{6}
\newcommand{\NCLS}{4}

\newcommand{\NDROP}{4489}

\newcommand{\NMSP}{121}
\newcommand{\NMSPBUD}{121}
\newcommand{\NNOM}{25920}

\newcommand{\NPHASE}{180}

\newcommand{\NPRESC}{22}
\newcommand{\NRADIO}{205}

\newcommand{\NTEMPL}{21431}
\newcommand{\NVAR}{8}
\newcommand{\NYOUNG}{84}
\newcommand{\NZETA}{90}

\newcommand{\OBSRone}{0.91}

\newcommand{\OBSRoneCI}{0.91^{+0.29}_{-0.34}}

\newcommand{\POPSHIFTREC}{5.2}
\newcommand{\POPSHIFTTRUE}{10}

\newcommand{\PRESCCOVHI}{81}
\newcommand{\PRESCCOVLO}{0}

\newcommand{\PRESCHI}{3.77}
\newcommand{\PRESCLO}{0.29}

\newcommand{\REDGOOD}{0.82}
\newcommand{\REDPOOR}{3.69}

\newcommand{\RHOTAXRED}{+0.80}
\newcommand{\RIMDEG}{8.13}

\newcommand{\RTHREEBOTHCOV}{96.0}

\newcommand{\RTHREEONECOV}{80.0}

\newcommand{\RoneSpanA}{85.0}
\newcommand{\SLOPECEIL}{1.77^{+0.23}_{-0.21}}
\newcommand{\SLOPEOBS}{0.21^{+0.26}_{-0.24}}

\newcommand{\SWCOV}{78.7}

\newcommand{\SWINJBITS}{4.15}
\newcommand{\SWINJBITSTPC}{1.89}

\newcommand{\SYMMAX}{5\times10^{-14}}

\newcommand{\TAXFAIR}{2.16}

\newcommand{\TAXGOOD}{0.61}
\newcommand{\TAXPOOR}{4.32}
\newcommand{\TAXRone}{2.16}
\newcommand{\TAXRoneCI}{2.16^{+0.30}_{-0.26}}

\newcommand{\TMAX}{638}
\newcommand{\TMIN}{17}

\newcommand{\TRSWCOV}{80.0}

\newcommand{\UNIONCOV}{95.2}

\newcommand{\rlc}{\ensuremath{R_{\rm LC}}}
\newcommand{\dchi}{\ensuremath{\Delta\chi^2}}
\newcommand{\zf}{\ensuremath{\zeta_{\rm f}}}
\newcommand{\MLZFBASE}{21.49}

\title[Model misspecification limits gamma-ray pulsar geometry]
{Model misspecification, not photon noise, limits geometric inference from $\gamma$-ray pulsar profiles}

\author[J. Coronado-Bl\'azquez]{
J. Coronado-Bl\'azquez$^{1}$\thanks{E-mail: j.coronado.blazquez@gmail.com}
\\
$^{1}$\textit{Banco de España, C/ Alcalá 48, 28014 Madrid, Spain}
}

\pubyear{2026}

\begin{document}
\label{firstpage}
\pagerange{\pageref{firstpage}--\pageref{lastpage}}
\maketitle

\begin{abstract}
Magnetic obliquities and viewing angles derived from $\gamma$-ray pulsar
light-curve fits are quoted with uncertainties of a few degrees. We ask
how much geometric information a light curve carries, and what limits it.
We fit all \NALL\ profiles of the Third \textit{Fermi}-LAT Pulsar Catalogue with
\NTEMPL\ ray-traced templates from \NCLS\ types of emission models, and quantify
the information as the reduction of the acceptable region in the
obliquity--viewing-angle plane. A standard $\chi^2$ threshold gives regions that
contain the true geometry only \COVNOMJ~per~cent of the time; the threshold has to
be calibrated on matched injections to reach 95~per~cent. With calibrated
thresholds the acceptable regions are large and split into many separate islands,
so a parameter range for a single pulsar means little. There is also a
large gap between the information expected from synthetic profiles with the same
photon statistics, whose geometry the models can reproduce, and that obtained from
the real profiles; it is larger for pulsars that fit worse. Degrading the exposure of the brightest pulsars shows that the
information obtained does not rise as fast as expected with counts,
and can even decrease. Counter-intuitively, requiring the radio beam to be visible
and its peak to match the observed phase adds little robust information. Within the
tested atlas, geometric inference is therefore limited by the mismatch between
profiles and models, not by photon statistics. Whether force-free, resistive or current-sheet atlases recover the missing information is the natural next test.
\end{abstract}


\section{Introduction}
\label{sec:intro}

The rotational phase at which a pulsar's $\gamma$-ray photons arrive encodes the
shape of its magnetosphere. Since the first population of $\gamma$-ray pulsars
became available \citep{Abdo2013}, the standard route from a light curve to a
magnetic obliquity $\alpha$ and an observer angle $\zeta$ has been to compute a
library of model profiles over a grid in those angles and to select the best
match. \new{This approach started from the atlas of geometric light curves of
\citet{Watters2009}, was applied to the first bright \textit{Fermi} pulsars by
\citet{Romani2010}, to millisecond pulsars by \citet{Venter2012} and
\citet{Johnson2014}, and to young and middle-aged pulsars by
\citet{Pierbattista2015,Pierbattista2016}.} The Third \textit{Fermi}-LAT Pulsar
Catalogue \citep[3PC;][]{Smith2023} has made \NALL\ such profiles public\new{,
and has prompted a new round of work: global kinetic simulations
\citep{Cerutti2025}, synchro-curvature models fitted jointly to light curves and
spectra \citep{IniguezPascual2024,IniguezPascual2025}, striped-wind fits
\citep{Lorange2026}, and a quantitative comparison of the profiles themselves
\citep{GarciaTorres2025}.}

The magnetospheres used for this have become steadily more realistic. Vacuum
retarded-dipole geometry \citep{Deutsch1955,RomaniYadigaroglu1995,DyksRudak2003}
was followed by force-free and dissipative solutions with emission tied to the
accelerating field \citep{BaiSpitkovsky2010,Kalapotharakos2014}, and more
recently by current-sheet and striped-wind prescriptions in which the $\gamma$
rays come from beyond the light cylinder
\citep{PetriMitra2021,Benli2021,Petri2026resistive}. The trend is towards
emissivities with more spatial freedom: \citet{Petri2026atlas} shows that
polar-cap plasma loading, which breaks the north--south and azimuthal symmetry,
materially changes the predicted morphology. Joint radio and $\gamma$-ray fits,
in which the model is phase-aligned to the observed radio peak, are now
standard; \citet{Lorange2026} report $3\sigma$ intervals on $\alpha$ and $\zeta$
of order $10$--$16^\circ$ for $29$ 3PC millisecond pulsars. Radio polarimetry
\citep{BCW1991,Johnston2023} and pulsar-wind-nebula torus fitting
\citep{NgRomani2004} provide independent handles on the geometry.

Published $\gamma$-ray geometries are typically quoted with uncertainties of a
few degrees. Yet the same literature contains a warning about exactly this.
\citet{Johnson2014} observed that with geometric simulations ``it is almost
possible to reproduce any light curve shape for some combination of model
parameters and viewing geometry'', and \citet{BaiSpitkovsky2010} showed that
vacuum-dipole light-curve modelling carries large systematic uncertainty. If the
models are that flexible, a formal $\dchi$ interval computed inside one of them
measures the precision of a fit, not the geometric information the data supply.

\begin{newtext}
We ask two questions that best-fit-plus-error-bar reporting cannot answer.
\emph{How much geometric information does a $\gamma$-ray light curve carry?} We
measure it in bits: if the data rule out all of the $(\alpha,\zeta)$ plane except
a fraction $p$ of it, they supply $\log_2(1/p)$ bits (Section~\ref{sec:info}).
\emph{What limits that information, the photons or the model?} For every pulsar
we generate synthetic light curves with the same photon counts and noise, but
whose true geometry is one the template library can reproduce, and measure the
information they would yield. That is what these photons could deliver if the
library were adequate. The shortfall of the real profile relative to it, which we
call the model deficit, is geometry that is in the data but that the models
cannot use. A $\chi^2$ threshold is only meaningful if it is known to contain the
true geometry, so before anything else we calibrate it by injection.
\end{newtext}

Section~\ref{sec:library} describes the template library, Section~\ref{sec:data}
the data, Section~\ref{sec:method} the statistical construction and
Section~\ref{sec:results} the results; Section~\ref{sec:discussion} discusses
their implications.

\section{The template library}
\label{sec:library}

\subsection{Field and ray tracing}

We work in units with $c = \Omega = 1$, so the light-cylinder radius is
$\rlc = 1$. The magnetosphere is the retarded field of a point magnetic dipole
\citep{Deutsch1955},
\begin{equation}
\mathbf{B} = \frac{3\hat{\mathbf{n}}(\hat{\mathbf{n}}\cdot\mathbf{m}) - \mathbf{m}}{r^{3}}
 + \frac{3\hat{\mathbf{n}}(\hat{\mathbf{n}}\cdot\dot{\mathbf{m}}) - \dot{\mathbf{m}}}{r^{2}}
 + \frac{\hat{\mathbf{n}}(\hat{\mathbf{n}}\cdot\ddot{\mathbf{m}}) - \ddot{\mathbf{m}}}{r},
\end{equation}
with $\mathbf{m}$ and its derivatives evaluated at the retarded time $t - r$,
$\hat{\mathbf{n}} = \mathbf{r}/r$ and
$\mathbf{m}(t) = (\sin\alpha\cos t,\, \sin\alpha\sin t,\, \cos\alpha)$. Here
$\alpha$ is the angle between the magnetic and rotation axes and $\zeta$ the
angle between the line of sight and the rotation axis. Field lines are traced
with a fourth-order Runge--Kutta integrator, and the polar-cap rim is found by
bisection on magnetic colatitude. Emission is tangent to $\mathbf{B}$ in the
corotating frame, and photons are binned in observer phase
\begin{equation}
\Phi = -\phi_{\rm ph} - \hat{\mathbf{n}}_{\rm ph}\cdot\mathbf{r},
\label{eq:phase}
\end{equation}
which includes aberration and time of flight.

\begin{newtext}
We adopt $R_\star/\rlc = 0.02$ for every pulsar. The true ratio is not constant: for
$R_\star = 12$~km it runs from about $5\times10^{-4}$ for the slowest pulsars to
about $0.1$ for the fastest millisecond pulsars, two orders of magnitude. We use one
value for four reasons.

\emph{It lies between the two ends.} A young pulsar with $P\approx50$~ms has
$R_\star/\rlc\approx0.005$ and a millisecond pulsar with $P\approx3$~ms about $0.08$;
$0.02$ is their geometric mean, so at these two reference points it is off by a factor
of only $4$ in either direction.

\emph{The effect of the ratio is limited.} The retarded dipole is scale-free in
$r/\rlc$, so $R_\star/\rlc$ only sets where the field lines are anchored, through the
polar-cap rim $\arcsin\sqrt{R_\star/\rlc}$, and the lowest altitude at which emission
can start. The dependence is a square root: a factor $4$ in the ratio changes the cap
size by a factor $2$ ($4.0^\circ$ at $0.005$, $8.1^\circ$ at $0.02$, $16^\circ$ at
$0.08$). Moreover, three of the four classes place the emission well above the
surface by construction (the outer gap beyond the null-charge surface, the
altitude-limited gap above $0.35$--$0.5\,\rlc$, the striped wind outside the light
cylinder), so for them the ratio matters only through the rim that selects the open
field lines.

\emph{The radio beam cannot drive the conclusions.} The radio altitudes are fixed in
units of $\rlc$, but the radio constraint is a union over a deliberately wide family of
beams (Section~\ref{sec:radio}), which for millisecond pulsars includes altitudes
below the stellar surface and so only makes it more permissive, and it supplies little
information (\GAINVISR\ and \GAINLAGR\ bits; Section~\ref{sec:radioresults}). The
headline results, the information from the $\gamma$-ray profile and the model deficit,
do not use the radio beam at all.

\emph{A sensitivity test bounds the effect.} In an exploratory test, profiles generated with $R_\star/\rlc = 0.005$--$0.05$ were
refitted with the $R_\star/\rlc = 0.02$ library. A wrong stellar radius is one form of
model misspecification; it leaves the recovered geometry unbiased up to $3\times10^{4}$
counts and shifts it only for the brightest millisecond-pulsar profiles. A library
with pulsar-specific ratios would be a natural refinement.
\end{newtext}

\subsection{Emission zones}
\label{sec:zones}

Following \citet{DyksRudak2003}, \citet{RomaniYadigaroglu1995} and
\citet{Watters2009} we implement three inner-magnetosphere classes. In the
two-pole caustic (TPC, slot-gap) class emission comes from field lines with
open-volume coordinate $r_{\rm ov} \in [1-w, 1]$, from the surface to $r<\rlc$
and cylindrical radius $<0.95\,\rlc$, at both poles. The outer gap (OG) uses the
same field lines beyond the null-charge surface, and the altitude-limited outer
gap \citep[alOG, cf.][]{Johnson2014} replaces the null-charge boundary by a free
inner radius $r_{\rm min}$. A fourth class is physically distinct: in the
split-monopole striped wind \citep{PetriMitra2021,Benli2021} the $\gamma$ rays
are radiated by the current sheet \emph{outside} the light cylinder, with
radially beamed emission and Doppler factor $\mathcal{D}^3$ for wind Lorentz
factor $\gamma_{\rm w}$; this changes the emission site and the origin of the
caustics rather than reparametrising the gap models.

We use \NVAR\ variants of these \NCLS\ classes: TPC at $w=0.05$ and $0.10$;
alOG at $r_{\rm min}=0.35$ and $0.50\,\rlc$; OG; and striped wind at
$\gamma_{\rm w}=8$ and $15$ with emissivity index $q=2$, plus $\gamma_{\rm w}=8$
with $q=3$. \new{Two TPC gap widths are not two independent physical models.}
The radio beam is a hollow cone plus core on a thin shell at altitude
$r_{\rm em}/\rlc \in \{0.02, 0.05, 0.10, 0.20\}$ \citep[cf.][]{KijakGil2003},
traced through the same machinery so that the radio-to-$\gamma$ lag emerges in
the single phase convention of equation~(\ref{eq:phase}).

\begin{figure*}
\includegraphics[width=\textwidth]{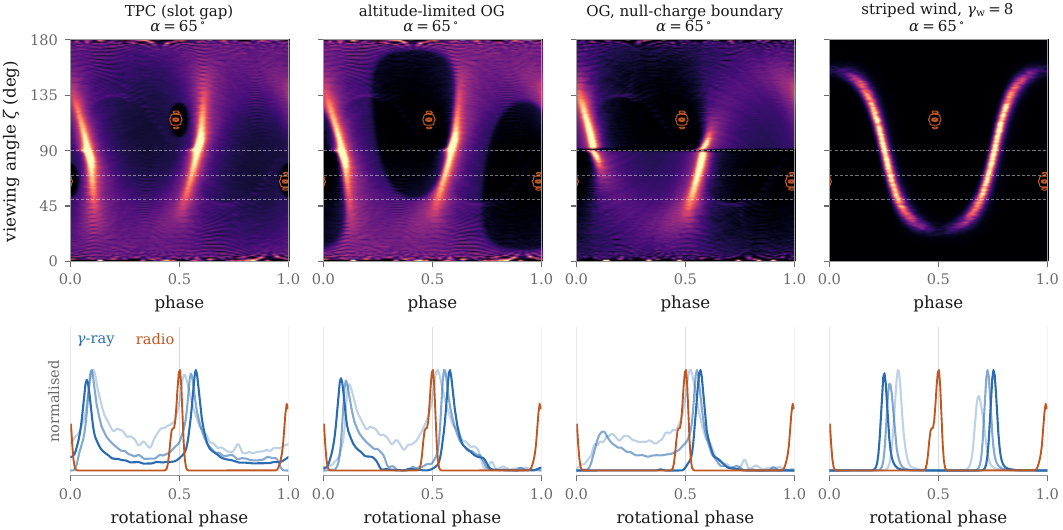}
\caption{The template library. Top: sky maps of emitted intensity against
rotational phase and viewing angle for one variant of each of the \NCLS\
physical classes, with the $25$~per~cent contour of the radio beam in orange.
Bottom: light curves cut from those maps at $\zeta = 50^{\circ}$, $70^{\circ}$
and $90^{\circ}$, with the radio profile at $\zeta = 90^{\circ}$ in orange.}
\label{fig:engine}
\end{figure*}

\subsection{Templates and validation}
\label{sec:templates}

A \emph{template} is one light curve: a row of a sky map at fixed variant,
obliquity and viewing angle, in \NPHASE\ phase bins, normalised to unit sum.
Obliquity runs over \NALPHA\ values from $2\fdg5$ to $90^\circ$, and
$\zeta$ over \NZETA\ values at $2^\circ$ spacing, so
$N_{\rm nominal} = \NVAR\times\NALPHA\times\NZETA = \NNOM$; \NDROP\ cells receive
no emission, leaving $N=\NTEMPL$ templates .

The ray tracer passes four checks: $\nabla\cdot\mathbf{B}$ vanishes to $\DIVB$
(median); the near field at $\alpha=0$ reduces to the static dipole; the polar-cap rim
at $\alpha=0$ equals $\arcsin\sqrt{R_\star/\rlc}=\RIMDEG^\circ$; and, because both
poles emit identically in the three gap classes, every sky map obeys
\begin{equation}
H(\zeta, \Phi) = H(180^{\circ}-\zeta,\, \Phi + 1/2)
\label{eq:sym}
\end{equation}
to $\SYMMAX$ at worst (below $\alpha = 90^\circ$).  Equation~(\ref{eq:sym}) is a
property of symmetric two-pole models, not of nature: within them $\zeta$ and
$180^{\circ}-\zeta$ give identical light curves, so we report the folded angle
$\zf \equiv \min(\zeta, 180^\circ-\zeta)$. The degeneracy is already noted by
\citet{Benli2021} and \citet{Lorange2026}, who break it with information
external to the light curve.

\section{Data}
\label{sec:data}

We use the 3PC profile release \citep{Smith2023}: \NALL\ pulsars, of which
\NRADIO\ have a phase-aligned radio profile (\NMSP\ millisecond and \NYOUNG\
non-recycled). The $\gamma$-ray and radio extensions span \emph{two}
rotations for display; the second cycle reproduces the first to \DUPDEV, so
only the first is used (using both double counts the photons and shrinks the
accepted set to \DUPNACC\ of its correct size). Profiles are rebinned by a power
of two so that none exceeds \MAXBINS\ bins.

\begin{newtext}
The profiles are weighted counts with sub-Poisson errors. The error scale is
therefore matched object by object in every simulation of this paper.
\end{newtext}

We adopt the phase of the tallest radio bin as the observed radio peak phase
(other definitions leave the conclusions unchanged).

\section{Method}
\label{sec:method}

\subsection{Template fit and acceptable sets}
\label{sec:like}

For a profile with rebinned counts $c_k$ and errors $\sigma_k$ and a template
$q$ shifted circularly by $s$ bins we minimise
\begin{equation}
\chi^2(s) = \sum_{k} \sigma_k^{-2}\left(c_k - u\,q_{k+s} - v\right)^2
\label{eq:chi2}
\end{equation}
over the amplitude $u$ and the unpulsed level $v$, both linear and solved analytically at each shift. We take $\nu = n-4$. Sub-bin phase shifts do not change the
conclusions. The residuals of the best fit are autocorrelated, and the
correlation tracks the best-fit reduced $\chi^2$, which points to missing profile
structure rather than instrumental covariance. For each pulsar the acceptable set is
\begin{equation}
\mathcal{A}(t) = \Big\{ \text{templates} :\;
\chi^2 - \chi^2_{\min} < t \, \max\!\left(\chi^2_{\min}/\nu,\, 1\right) \Big\},
\label{eq:accset}
\end{equation}
minimised over shift for each template. Here $t$ is the acceptance multiplier, chosen as described in Section~\ref{sec:calib}.
The set is built from the whole library, so templates of all four emission classes
compete on equal terms. The nominal choice is $t=6.17$, the
Wilks value for two parameters; the rescaling by the reduced $\chi^2$ is a
pragmatic prescription for an imperfect model.

\subsection{Calibrating the acceptance threshold}
\label{sec:calib}

\begin{newtext}
The threshold $t$ decides which templates count as acceptable, so it must be
checked. We call $t$ calibrated if the acceptable set contains the true geometry
in $95$~per~cent of simulated pulsars; that fraction is the \emph{coverage}. We
measure it by injection: for every real pulsar we simulate synthetic profiles
with its bin count, photon counts, background and error scale, whose true
$(\alpha,\zf)$ is known, and run the same pipeline. Two kinds of truth are
used in equal numbers: (B) an in-library geometry placed half a grid step off the
grid, which carries statistical error but no model error; and (C) a geometry from
a separate grid whose emissivity breaks the north--south and radial symmetries of
the library, which adds genuine misspecification. We count the set as covering
only if it contains a template within half a grid step of the truth in
\emph{both} coordinates at once (joint coverage), because that is what the
area-based information of Section~\ref{sec:info} measures; bracketing each
coordinate separately is a weaker property and overstates the reliability of
fragmented sets. We choose $t$ so that coverage reaches $95$~per~cent. One value of $t$ is used for
each pulsar, for all templates of all four classes together; it depends on the pulsar
only through how well its best template fits (its best-fit reduced $\chi^2$), because
a profile that fits worse needs a wider threshold. It is not tuned class by class.
\end{newtext}

\subsection{Measuring information}
\label{sec:info}

The information a constraint supplies is the reduction, in bits, of the
prior-weighted area of the $(\alpha,\zf)$ region that remains acceptable,
\begin{equation}
I \;=\; -\log_2 \frac{\displaystyle\int_{\mathcal{A}} \sin\alpha\,\sin\zeta \,
{\rm d}\alpha\,{\rm d}\zeta}
{\displaystyle\int \sin\alpha\,\sin\zeta \, {\rm d}\alpha\,{\rm d}\zeta},
\label{eq:info}
\end{equation}
where $\mathcal{A}$ is the acceptable set and the weight is the isotropic prior.
\new{An acceptable set covering half the prior area supplies $1$~bit, a quarter
$2$~bits; localising both angles to $\pm5^\circ$ around $45^\circ$ would be
$6.0$~bits.} Unlike the width of a marginal range, $I$ handles fragmented sets correctly: two
isolated one-degree islands $60^\circ$ apart have a $60^\circ$ range but occupy almost
no area, and fragmented sets are the normal case here. It is evaluated on the discrete grid, with each geometry counted once
however many variants reach it.

\subsection{Ceiling and model deficit}
\label{sec:deficit}

We quantify the model deficit as the difference between the information we could
expect to extract from a pulsar's photons and the information actually obtained from
its observed profile. To estimate the former, for every pulsar we inject \NCEILDRAW\
synthetic profiles with the same bin count, photon counts, background and error scale
as the real one, but whose true geometry is one that the library can reproduce (placed
half a grid step off the grid). Each is fitted with the same pipeline and the same
library as the real profile, and the ceiling $I_{\rm ceiling}$ of the pulsar is the
average of the information obtained from these fits. It is what these photons deliver
if the library were adequate: a ceiling for this atlas, not an absolute limit. The
injected geometries are drawn from the pulsar's own set of acceptable fits (those that
describe its real profile), weighted by the same prior, so that injected and real
profiles are compared for geometries that are equally identifiable. The model deficit
is
\begin{equation}
\text{model deficit} \;=\; I_{\rm ceiling} - I_{\rm observed}.
\label{eq:tax}
\end{equation}
It contains everything that makes a real profile differ from a matched synthetic one:
forward-model mismatch above all, but also unmodelled covariance between bins. We
interpret it principally as model incompatibility.

\subsection{Radio constraints}
\label{sec:radio}

To attribute constraint to its source we compare three nested regimes: R1, the
$\gamma$-ray profile shape alone with the phase zero point free; R2, additionally
requiring the template's radio beam to be visible, since the pulsar is
radio-loud; and R3, additionally requiring the model radio peak to coincide with
the observed one within a phase tolerance ($0.03$), allowing either magnetic
pole. R2 is the control that makes R3 interpretable: without it the radio phase
would be credited with constraint that merely shrinks the template pool to
radio-visible geometries. Which geometries count as visible is a modelling
choice, so we do not commit to one beam. The candidate family comprises \NPRESC\
prescriptions (ray-traced cone-plus-core maps at several altitudes and
visibility thresholds, and analytic polar-cap beams of half-angle
$\kappa\sqrt{r/\rlc}$), and R2 admits a geometry if \emph{any} member makes it
visible. A
geometry is therefore rejected only if every member of the family rejects it.

\section{Results}
\label{sec:results}

\subsection{The calibration works, with one exception}
\label{sec:coverage}

The nominal threshold $t=6.17$ (Section~\ref{sec:like}) gives regions that contain the
true geometry in only \COVNOMJ~per~cent of injections. The calibrated rule for $t$
(Section~\ref{sec:calib}) gives \COVCALJ~per~cent out of sample (\COVCALB~per~cent for
in-library and \COVCALC~per~cent for out-of-library truths). The calibrated values of $t$
run from \TMIN\ to \TMAX, depending on how well the best template fits, because the
nominal rule ignores the mismatch between models and data. The same rule works well
across true geometries, fit qualities and brightness, for all emission classes but one.

The exception is the striped-wind class, for which the rule gives only
\SWCOV~per~cent (\TRSWCOV~per~cent with physically traced off-grid truths).
Striped-wind templates change quickly with $\alpha$, so an off-grid truth is well fitted
by a wrong neighbouring template, the reduced $\chi^2$ never signals a problem, and the
threshold is too small for them. A multiplier specific to striped-wind templates could
be calibrated to restore $95$~per~cent, at the price of larger acceptable sets, and so
lower information, wherever these templates fit. We keep a single multiplier and report
the shortfall. Because the injections used for the ceiling (Section~\ref{sec:deficit})
include striped-wind truths, we also checked that the deficit is not sensitive to their
share: it stays between \MIXLOCOND\ and \MIXHICOND\ bits for every reweighting of the
class mixture except a single class alone.

\subsection{What an acceptable set looks like}
\label{sec:hetero}

\begin{figure*}
\includegraphics[width=\textwidth]{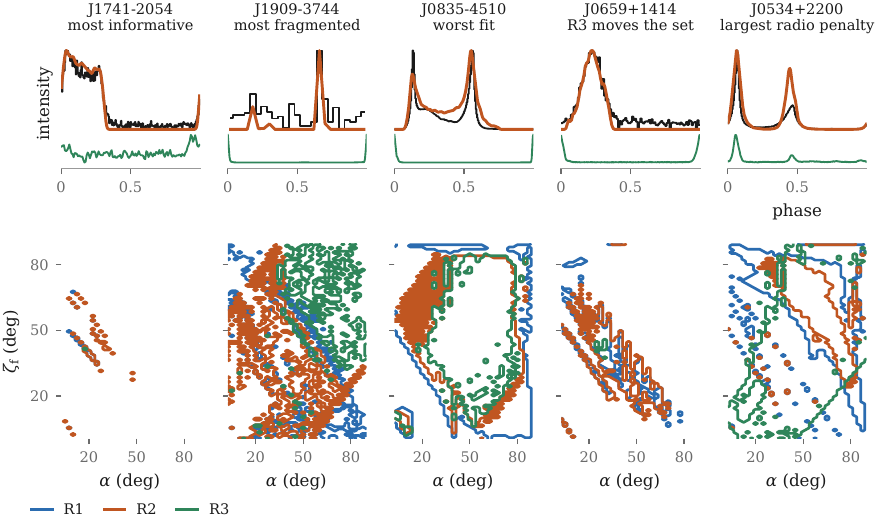}
\caption{Five acceptable sets, chosen to show the range of topologies rather
than a typical case. Each column is one pulsar: the 3PC profile with the
best-fitting template (orange) and the phase-aligned radio profile (green)
above, and the calibrated acceptable set in the $(\alpha, \zf)$ plane below,
with R1, R2 and R3 overlaid. The sets are built with the full library, so a template
of any of the four emission classes counts.} From left: a comparatively well constrained
object; a strongly multimodal one; a poor fit, whose acceptable set is large
\emph{because} the calibrated threshold responds to the fit quality; one in
which R3 selects an island far from the R2 solution; and one whose radio lag is
hard to accommodate. Islands, not intervals, are the normal case.
\label{fig:example}
\end{figure*}

Figure~\ref{fig:example} shows five acceptable sets chosen to span the range of
behaviour. Over the whole sample, the $\gamma$-ray profile shape alone supplies a
median of $\OBSRoneCI$~bits about $(\alpha,\zf)$ (bootstrap over pulsars), and \FRACZERO~per~cent of pulsars supply
less than $0.1$~bit: for them the calibrated region is, to within a factor $1.07$
in area, the whole plane. The acceptable $\alpha$ range spans the entire sampled
interval for \FRACFULLA~per~cent of pulsars (\FRACFULLZ~per~cent for $\zf$), and
the median set breaks into \MEDNCOMP\ disjoint islands on our grid, a count that is not
converged and grows under grid refinement, so it is a lower bound on the fragmentation. Refining the template grid changes the
information by only about $0.05$~bits (median). The
marginal range is close to useless as a summary, which is why we use $I$.
Millisecond pulsars supply less (\BITSMSP~bits) than non-recycled ones
(\BITSYOUNG~bits), and the best-fitting third of the sample supplies
\BITSGOOD~bits against none for the worst-fitting third.

\subsection{The model deficit}
\label{sec:ceiling}

Wide acceptable sets could mean either of two very different things. The light
curves might be intrinsically uninformative, in which case nothing can be done.
Or the library might be unable to reproduce them, in which case the information
is there and the models are failing to extract it. These have opposite
consequences for what to do next, and they can be separated.

Matched synthetic profiles yield a median ceiling of $\CEILRoneCI$~bits against
the observed $\OBSRoneCI$, and the median per-object deficit is
$\TAXRoneCI$~bits, about three quarters of the ceiling. The deficit is strongly
associated with the best-fit reduced $\chi^2$ (Spearman $\rho=\RHOTAXRED$): it is
\TAXGOOD~bits for the third of pulsars that fit best (median reduced $\chi^2$
\REDGOOD), \TAXFAIR\ for the middle third and \TAXPOOR\ for the third that fit
worst (median reduced $\chi^2$ \REDPOOR). The reduced $\chi^2$ is therefore a
cheap diagnostic of how much of a quoted geometric error bar is real, though not a
validated predictor.

\subsection{Does more exposure help?}
\label{sec:degrade}

\begin{figure*}
\includegraphics[width=\textwidth]{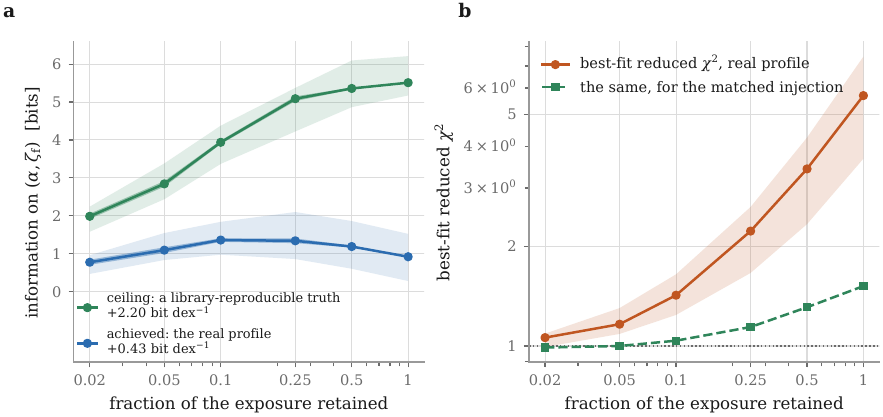}
\caption{Degrading each pulsar's own exposure, for the \DEGNOBJ\ brightest 3PC
pulsars. (a) Median information against the retained fraction of the exposure:
the ceiling from matched injections (green) and the information obtained from
the real profile (blue). Light bands are bootstrap $95$~per~cent intervals over
objects, dark bands the spread over independent thinning realisations; slopes are
regression slopes with a separate offset for each pulsar. (b) The best-fit reduced $\chi^2$ of the real
profile grows with exposure, so the calibrated threshold widens, while that of
the matched injections stays near unity.}
\label{fig:exposure}
\end{figure*}

Across the catalogue the ceiling rises with pulsed counts at $\SLOPECEIL$~bits per
decade, while the information obtained rises at only $\SLOPEOBS$. To see how the
information evolves with exposure within a single pulsar, we rescaled each pulsar's
profile to a fraction $f$ of its exposure,
\begin{equation}
c' = f c + \sqrt{f(1-f)}\,\sigma z, \qquad
\sigma' = \sqrt{f}\,\sigma, \qquad z \sim \mathcal{N}(0,1),
\label{eq:thin}
\end{equation}
so that the rescaled profile has the mean and variance of an observation with exposure
$f$, and reran the same pipeline, with matched injections at the same exposure.
Applied to the \DEGNOBJ\ brightest pulsars over a factor $50$ in exposure
(Fig.~\ref{fig:exposure}), the ceiling rises by $\DEGSLOPECEIL$~bits per decade of
exposure: the photons do carry more geometry. The information actually obtained rises by
only $\DEGSLOPEOBS$. The reason is that with more photons the statistical errors shrink,
so the same mismatch between profile and model becomes more significant: the best-fit
reduced $\chi^2$ grows from \DEGREDLO\ at $2$~per~cent of the exposure to \DEGREDHI\ at
full exposure, and the acceptance threshold has to widen to keep $95$~per~cent coverage.
The two effects nearly cancel, so the acceptable region barely shrinks. At the highest
exposures the information obtained actually decreases (Fig.~\ref{fig:exposure}a). The
precision that more exposure seems to buy is precision within a model that the same
exposure shows to be wrong.

\subsection{What the radio data add}
\label{sec:radioresults}

Requiring the geometry to be radio-visible removes part of the $(\alpha,\zf)$ plane
before the $\gamma$-ray data are consulted, so the apparent gain depends on the assumed
radio beam: across the \NPRESC\ beam prescriptions it runs from \PRESCLO\ to \PRESCHI\
bits, and it simply reflects how much of the plane each beam excludes, not what the
light curve says. The cut is also risky. If the assumed beam is wrong it can exclude the
true geometry, and applying any single prescription gives a coverage of only
\PRESCCOVLO\ to \PRESCCOVHI~per~cent, depending on the prescription. We therefore accept a
geometry if any prescription of the family makes it visible, which restores
\UNIONCOV~per~cent coverage and leaves a gain of \GAINVISR~bits.

Requiring in addition that the model radio peak match the observed radio phase removes
geometries (about half a bit at a fixed threshold) but degrades the $\gamma$-ray fit for
\FRACWORSE~per~cent of the pulsars; the calibrated threshold then widens in response, and
the net gain is only \GAINLAGR~bits. We allow the observed radio peak to come from either
magnetic pole, because assuming a single pole covers the truth only
\RTHREEONECOV~per~cent of the time when the peak can come from either
(\RTHREEBOTHCOV~per~cent for the either-pole version).

Requiring a pulsar to be radio-visible, and its radio peak to match the observed phase,
therefore does not bring enough information to reduce the model deficit of
Section~\ref{sec:ceiling}: the two gains, \GAINVISR\ and \GAINLAGR\ bits, are each more
than ten times smaller than the deficit of \TAXRone\ bits.

\subsection{What carries the information in a profile?}
\label{sec:ml}

To see which features of a profile carry the information, we trained a gradient-boosted
regression model \citep{Prokhorenkova2018} on the simulated library. Its inputs are
simple measurements of the profile, such as the number and separation of the peaks,
their widths, the duty cycle and the asymmetry. On templates it has not seen, it
recovers $\alpha$ to $\MLAMAE^\circ$ and the folded viewing angle $\zf$ to
$\MLZFMAE^\circ$ (mean absolute error), against $\MLABASE^\circ$ and $\MLZFBASE^\circ$
for the trivial guess of always predicting the median value. Shapley values
\citep{Lundberg2017} show that the $\alpha$ information sits mainly in the number and
separation of the peaks, and the $\zf$ information in the asymmetry and duty cycle of the
profile. The hemisphere of $\zeta$ cannot be recovered: unfolded $\zeta$ is predicted no
better than the trivial guess ($\MLZMAE^\circ$ against $\MLZBASE^\circ$), as expected
from equation~(\ref{eq:sym}), and even for north--south-asymmetric truths the best fit
picks the correct hemisphere only \HEMIOK~per~cent of the time, which is chance.

On the real profiles, the model's own uncertainty estimates are far too small
($\MLQWREAL^\circ$, against $\RoneSpanA^\circ$ for the calibrated acceptable sets) and do
not track which pulsars are hard to fit. We therefore use the regression model only to
interpret the library, not to measure real pulsars. This is the model deficit seen from
another direction.

\section{Discussion}
\label{sec:discussion}

\subsection{What would improve $\gamma$-ray pulsar geometry}

Within the atlas tested here, the median pulsar obtains \OBSRone\ of the \CEILRone\
bits its photons could support. Four practical
consequences follow.

\emph{More \textit{Fermi} exposure would not have sharpened the geometries of the
bright pulsars we degraded.} This is a statement about the \DEGNOBJ\ brightest
pulsars, over the factor $50$ in exposure they span; it says nothing about fainter
pulsars, longer exposures, energy-resolved profiles or methods that do not use a
template atlas. The gain from exposure is positive but small, not zero.

\emph{Effort is better spent on the forward model than on the fit.} The third of
pulsars that fit best have a median deficit of \TAXGOOD\ bits, against \TAXPOOR\
bits for the third that fit worst, so a library that fitted everyone as well as the
best third would remove much of the deficit, provided the improvement came from better
physics rather than extra freedom. Force-free, dissipative and current-sheet atlases
\citep{Kalapotharakos2014,PetriMitra2021,Petri2026resistive,Petri2026atlas} fit
better, but by adding freedom, which can also enlarge the set of geometries that fit
acceptably. Repeating the ceiling and exposure experiments on such an atlas would
settle the balance.

\emph{Published geometries should be reported with their reduced $\chi^2$ and as
sets.} A $\dchi$ interval computed inside one model is not a geometric uncertainty:
the calibrated multiplier $t$ of equation~(\ref{eq:accset}) runs from \TMIN\ to
\TMAX\ here, against the nominal $6.17$, and is largest where the fit is worst. These
values belong to this library and noise model; what transfers is the procedure of
checking a threshold by injection against the quantity actually reported. For
\FRACZERO~per~cent of the sample the set is almost the whole plane, so any geometry
quoted for them rests on constraints from outside the light curve. An external
constraint, a radio-visibility cut above all, should be reported with the prior area it
removes and its coverage when its own model is allowed to be wrong.

\emph{Population studies need the full acceptable sets.} With about one bit per pulsar,
individual geometries are poorly known. Population
properties, such as whether magnetic axes align with age, can still be studied, but only
if each pulsar's full acceptable set, rather than a best fit, enters the analysis. More
pulsars help: the statistical error on a population property shrinks as the sample grows.
They do not remove the systematic error from model misspecification, which affects all
pulsars alike. In our controlled demonstration, a true $\POPSHIFTTRUE^\circ$ shift between
two populations was recovered as $\POPSHIFTREC^\circ$, so the recovered difference is
compressed and must be calibrated by injection, as done here for individual pulsars.

\subsection{Comparison with published precision}

The most directly comparable work is \citet{Lorange2026}, who fit $29$ 3PC
millisecond pulsars with a striped-wind model, phase-aligned to the radio peak,
and report $3\sigma$ intervals of $10$--$16^\circ$. Our millisecond-pulsar
subsample of \NMSPBUD\ objects, under the closest constraint (R3), has a median
calibrated $\alpha$ range of \MSPSPANA$^\circ$, essentially the full sampled interval. The two
are not in contradiction: their intervals condition on one model family and do not
include the cross-model discrepancy measured here, while ours span \NCLS\
classes with a threshold calibrated to contain the truth $95$~per~cent of the
time under the misspecifications tested. Their $\chi$--$\zeta$ symmetry, broken
with measured orbital inclinations, is the same degeneracy as
equation~(\ref{eq:sym}).

A direct comparison with single-model intervals would need the fit to be restricted to
the correct class, which is not done here; the ceiling serves as a stand-in. For matched
injections whose geometry the library can reproduce, the median acceptable region
covers $2^{-\CEILRone}\approx8$~per~cent of the prior area, against
$2^{-\OBSRone}\approx53$~per~cent for the real profiles. By class of the injected truth, the median information of the matched injections is
\SWINJBITSTPC\ bits for TPC templates ($2^{-\SWINJBITSTPC}\approx27$~per~cent of the prior
area) and \SWINJBITS\ bits for striped-wind templates, the latter inflated by the
under-coverage of Section~\ref{sec:coverage}. Restricting the fit to the correct class
would remove the degeneracy between classes, so these numbers are, if anything,
conservative for a single model. We quote areas rather than ranges because
the sets are fragmented (Section~\ref{sec:hetero}), so a range of $\alpha$ is not a
meaningful summary.

\subsection{Limitations}

\begin{newtext}
The magnetospheres are retarded vacuum dipoles (three classes) and a split
monopole (one); our out-of-library truths break the emissivity symmetry but share
the vacuum field, and a force-free field is untested. The ceiling is defined
with respect to this library, and the calibration is conditional on the
emissivity perturbations spanning the real departures: if these are larger, the
information values are upper limits and the deficit a lower bound. The
striped-wind under-coverage is documented and propagated but not removed. The
stellar radius is fixed (Section~\ref{sec:library}). The union beam family does not
cover a beam outside it. Templates have \NPHASE\ phase bins, coarser than the data
for the brightest pulsars, and only integrated profiles above $100$~MeV are used.
\end{newtext}

\section{Conclusions}
\label{sec:conclusions}

\begin{newtext}
Within the atlas tested here, the claim that a $\gamma$-ray light curve pins a
pulsar's geometry to a few degrees does not survive calibration. A nominal Wilks
threshold gives regions that contain the true $(\alpha,\zf)$ cell
\COVNOMJ~per~cent of the time; a threshold calibrated by injection restores
\COVCALJ~per~cent, with striped-wind truths a documented exception
(\SWCOV~per~cent). The calibrated regions are fragmented and wide: the profile
shape supplies about one bit, and under $0.1$~bit for a third of the pulsars. The
same photons would supply $\CEILRoneCI$~bits if the library were adequate, a
median deficit of \TAXRone~bits that tracks the best-fit reduced $\chi^2$, and
degrading the exposure of the brightest pulsars shows that the information obtained
rises far more slowly than the information their photons could support. Radio
constraints add little that is robust. More exposure alone will therefore not
sharpen $\gamma$-ray geometries; effort belongs in the forward model, and
published geometries should be accompanied by their reduced $\chi^2$ and by the
acceptable set rather than an error bar. Whether force-free, resistive or
current-sheet atlases recover the missing information is the natural next test.
\end{newtext}

\section*{Acknowledgements}

This work made use of the Third \textit{Fermi}-LAT Pulsar Catalogue and its
public profile release.

\section*{Data availability}

This work uses only public data: the Third \textit{Fermi}-LAT Pulsar Catalogue and
its pulse-profile release \citep{Smith2023}, available from the \textit{Fermi}
Science Support Center.

\bibliographystyle{mnras}
\bibliography{refs}

\bsp
\label{lastpage}
\end{document}